\documentclass[a4paper,fleqn]{cas-sc}

\usepackage[authoryear]{natbib}
\usepackage{siunitx}
\DeclareSIUnit\torr{Torr}
\DeclareSIUnit\cpuhour{\mbox{CPU-h}}
\usepackage{xurl}

\defcitealias{usdoeofficeofsciencescbasicenergysciencesbesLinacCoherentLight2011}{SLAC, 2011}

\begin{document}
\let\WriteBookmarks\relax
\def\floatpagepagefraction{1}
\def\textpagefraction{.001}

\shorttitle{}

\shortauthors{C.M. Pierce}

\title [mode = title]{Particle Accelerator Scattering Calculations Through a Location-of-Loss Surrogate Model}

\author[1]{Christopher M. Pierce}[orcid=0000-0003-3433-9507]

\cormark[1]

\ead{pierce@xlight.com}

\credit{Conceptualization, Methodology, Software, Validation, Formal analysis, Investigation, Visualization, Writing -- original draft, review \& editing}

\affiliation[1]{organization={xLight Inc.},
            addressline={380 Portage Ave.},
            city={Palo Alto},
            postcode={94306},
            state={CA},
            country={USA}}

\cortext[1]{Corresponding author}

\begin{abstract}
Calculation of scattering losses, particularly Touschek scattering and Coulomb and Bremsstrahlung residual gas scattering, is important to the design of particle accelerators.
Conventional methods tend to be expensive, however, limiting their use as a design tool or in the control room.
In this work, we introduce a ``location-of-loss'' surrogate model to replace the expensive particle tracking step in scattering calculations.
Taking the Linac Coherent Light Source II (LCLS-II) as a test system, we explore architecture and dataset sampling choices that produce models with $<$\qty{1}{\metre} accuracy for longitudinally scattered particles and $<$\qty{10}{\metre} accuracy for transversely scattered particles.
The models were used to compute the deposition rate of scattered particles, which compared well against conventional calculations.
Time spent computing location of loss per point of origination went from $>$\qty{10}{\second} to \qty{1}{\milli\second} for longitudinal scattering and from $>$\qty{10}{\second} to $<$\qty{10}{\milli\second} for transverse scattering.
These results unlock a new performance regime for scattering calculations, allowing them to be computed in seconds instead of hours and bringing particle loss calculations to the control room and to interactive design.
\end{abstract}


\maketitle

Left unmitigated, particle loss in energy recovery linac (ERL) free electron lasers can damage sensitive components and limit the lifetime of these machines.
Calculation of the rate and location of losses is therefore important in their design and analysis.
In the Cornell ERL project definition design report, for example, collimator placement was informed by calculations of particle scattering \citep{hoffstaetterCornellEnergyRecovery2013}.
This type of calculation is typical in the design of other ERLs such as the KEK compact-ERL \citep{tanakaBeamLossStudies2014} and the candidate eRHIC ERL \citep{fedotovibserl}.
In experiments such as the CEBAF energy recovery demonstration, maximum achievable beam current was limited by loss, predominantly from beam halo \citep{mermingaIGHURRENTNERGY2003}.

Modeling work often focuses on two effects that are important in ERLs: residual gas scattering and Touschek scattering.
In residual gas scattering, an electron in the beam interacts with an atomic nucleus in a gas molecule left behind in the beamline due to imperfect vacuum conditions.
This scattering may be elastic (Coulomb scattering) or inelastic (Bremsstrahlung scattering).
In Touschek scattering, two electrons in the beam's rest frame interact, and in the process, momentum is transferred from the transverse plane to the longitudinal coordinate.
When the system is boosted to what an observer in the lab frame would see, the longitudinal momentum is scaled by the Lorentz factor ($\gamma$), which can be on the order of \numrange{1000}{10000} for light sources.
For either process, Touschek or gas scattering, when the particle exceeds the machine's momentum aperture, it will become lost somewhere downstream.

The rate and location of the lost particles from Touschek and gas scattering can be calculated numerically.
Scattering rates can be found analytically from beam and beamline parameters.
Then, each scattered particle may be tracked through the lattice to its location of loss.
The contributions from each phase space coordinate a particle may be scattered to and the contributions from scattering at each $s$-location along the lattice may be integrated over to find the total amount of scattering in the machine.
The integration is often performed using Monte Carlo methods, requiring many evaluations of an integrand that involves particle tracking.

It is this particle tracking step that limits the performance of scattering codes, leaving them to be performed in an offline manner, often on high-performance computing resources.
This has prevented scattering calculations from being used in the control room or in an interactive design setting.

Surrogate models have emerged as a tool in accelerator physics for replacing expensive functions that must be evaluated many times or in real time with machine learning models that are orders of magnitude faster at inference.
With a training dataset consisting of machine settings and beam summary statistics, the simulation can be treated as a black box and replaced by a data-driven machine learning model.
These models can then be used in place of the simulation, with multi-objective optimization being a common application \citep{edelenMachineLearningOrders2020a, bellottiFastEfficientFlexible2021, guptaImprovingSurrogateModel2021a}.
Others have explored learning the nonlinear transfer map between sections in the accelerator lattice to speed up particle tracking calculations \citep{sandbergSynthesizingParticleInCellSimulations2024,ivanovPhysicsbasedDeepNeural2020}.
The particle beam is naturally represented as a density in 6D phase space, and some recent work has focused on learning its distribution with generative modeling approaches, both for surrogate modeling and virtual diagnostic applications \citep{willmannLearningElectronBunch2023, pierceSymplecticNormalCoordinates,rousselPhaseSpaceReconstruction2023}.

Some limited work has already explored particle loss and aperture calculations using surrogate modeling.
Surrogate models have been built to directly model beam lifetime and losses within collimators as a function of the machine settings themselves \citep{arpaiaMachineLearningBeam2021, krymovaDatadrivenModelingBeam2023}.
Some success has been seen in surrogate modeling of dynamic aperture using labeled data of the radius at which particles become lost in rings as a function of machine configuration \citep{dicroceAssessingPerformanceDeep2024}.
Most closely related to the work in this article was the use of classifiers trained during Touschek scattering calculations to predict longitudinal momentum acceptance and speed up loss calculations by $>$\qty{80}{\percent} \citep{baoDatadrivenEvaluationOptimization2025}.
We extend this line of research to the prediction of not only the amount of loss, but also its location, covering both longitudinal and transverse scattering processes.

The rest of this article is dedicated to exploring the construction and use of a ``location-of-loss'' surrogate model and using it to speed up scattering calculations with experiments performed on the sc\_sxr lattice from LCLS-II along the way.
In Sec.~\ref{sec:numerical-calc} we explain in detail how scattering calculations are performed using conventional methods and show where surrogates have the potential to help.
In Sec.~\ref{sec:surrogate} we detail the training of surrogate models for the location-of-loss problem.
We explore several architectural choices to enable accurate representation of the dataset and give their results in Secs.~\ref{sec:logarithmic-sampling} and~\ref{sec:numerical-experiments}.
The surrogate model is then used to calculate scattering inside the sc\_sxr lattice, and the results are compared to the conventional calculation in Sec.~\ref{sec:comparison}.
We conclude with applications and possibilities for future exploration in Sec.~\ref{sec:conclusion}.

\section{Numerical Calculation of Scattering in Accelerators}\label{sec:numerical-calc}

Numerical techniques exist to calculate the effects of particle scattering in the accelerator.
In this section, we first describe the calculation of scattering rates for residual gas scattering and Touschek scattering.
Then, we walk through using them to calculate the total rate of scattering losses in the sc\_sxr lattice and their location of deposition.

As an approximation, particles are considered to be scattered from the beam centroid without considering the size or shape of the bunch in phase space.
Scattering then shows up as momentum kicks made to the particle in either the longitudinal coordinate ($p_z$) or the transverse coordinates ($p_x$/$p_y$).

Residual gas scattering is broken down further into Coulomb scattering and Bremsstrahlung scattering.
In Coulomb scattering, the particles receive a transverse kick as they are deflected by the heavy nuclei.
The differential cross section of scattering into a given solid angle $\Omega$ at scattering angle $\theta$ is,
\begin{equation}
    \frac{\mathrm{d}\sigma}{\mathrm{d}\Omega} = \frac{4 Z^2 r_e^2}{\beta^4 \gamma^2}
\frac{1}{\left(\theta^2 + \theta_{\mathrm{th}}^2\right)^2},
\qquad
\theta_{\mathrm{th}} = \frac{\alpha\, Z^{1/3}}{\beta\gamma},
\end{equation}
where $r_e$ is the classical electron radius, $\alpha$ is the fine structure constant, and $Z$ is the atomic number of the scattering gas species \citep{chaoHandbookAcceleratorPhysics2023}.
For Bremsstrahlung, the particles lose energy to photons that are radiated as they pass the heavier nuclei.
For the relative energy deviation $x$, this happens with the differential cross section,
\begin{equation}
    \frac{\mathrm{d}\sigma}{\mathrm{d}x} = \frac{16\alpha r_e^2}{3x}\, Z(Z+1)
\ln\!\left(\frac{184.15}{Z^{1/3}}\right)
\left(1 - x + \tfrac{3}{4}x^2\right),
\end{equation}
using the same constants as before.

The gas scattering rates we listed are quantified by the cross section of single particle scattering events.
For the purpose of our calculations, the cross section may be converted into the scattering rate as follows,
\begin{equation}
    \label{eq:gas-scattering-rate}
    r = N_{\text{beam}}n_{\text{gas}}(c\beta_0)\sigma_{\text{scat}},
\end{equation}
where $N_{\text{beam}}$ is the number of particles in the beam, $n_{\text{gas}}$ is the number density of gas particles, $c\beta_0$ is the velocity of the electrons, $\sigma_{\text{scat}}$ is the scattering cross section, and $r$ is the scattering rate (in particles per unit time).
The gas's number density can be calculated from pressure using the ideal gas law.
These rates also assume a single species residual gas, and for realistic machines the results must be averaged over a realistic spectrum.

Touschek scattering is a multiparticle effect.
Electrons scatter in the rest frame of the beam and can appear to have large longitudinal momentum kicks as transverse momentum is scaled by the Lorentz factor in the longitudinal direction when boosting back to the lab frame.
In general, the scattering rate is found by integrating the M{\o}ller scattering cross section over the two beam distributions (of each candidate scattering particle) and transforming into the lab frame.
We use the Piwinski formula, which treats the distribution as Gaussian and has the form,
\begin{equation}
\begin{split}
R(\delta_p) = {}&\frac{r_e^2 c\,\beta_x\beta_y\sigma_h N_b^2\,\tau_m}
{8\sqrt{\pi}\,\gamma^4\beta^2\,\sigma_{x\beta}^2\sigma_{y\beta}^2\sigma_z\sigma_p}
\sqrt{\pi\left(B_1^2-B_2^2\right)}\\
&\times\int_{\tau_m}^{\infty}
\biggl[\left(2+\frac{1}{\tau}\right)^2\left(\frac{\tau/\tau_m}{1+\tau}-1\right)\\
&\quad+ 1 - \sqrt{\frac{1+\tau}{\tau/\tau_m}}
- \frac{1}{2\tau}\left(4+\frac{1}{\tau}\right)\ln\frac{\tau/\tau_m}{1+\tau}\biggr]\\
&\times \exp(-B_1\tau)\, I_0(B_2\tau)\,\sqrt{\frac{\tau}{1+\tau}}\,\mathrm{d}\tau,
\end{split}
\end{equation}
with $\tau_m = \beta^2\delta_p^2$, $\tau = \beta^2\delta^2$, and the following constants,
\begin{align}
\frac{1}{\sigma_h^2} &= \frac{1}{\sigma_p^2} + \frac{\tilde D_x^2}{\sigma_{x\beta}^2} + \frac{\tilde D_y^2}{\sigma_{y\beta}^2},\\
\tilde D_{x,y} &= \alpha_{x,y} D_{x,y} + \beta_{x,y} D'_{x,y},\\
\sigma_{x,y}^2 &= \sigma_{x\beta,y\beta}^2 + \sigma_p^2 D_{x,y}^2, \\
B_1 &= \sum_{u=x,y}\frac{\beta_u^2}{2\beta^2\gamma^2\sigma_{u\beta}^2}
\left(1-\frac{\sigma_h^2\tilde D_u^2}{\sigma_{u\beta}^2}\right), \\
B_2^2 &= B_1^2 - \frac{\beta_x^2\beta_y^2\sigma_h^2
\left(\sigma_x^2\sigma_y^2 - \sigma_p^4 D_x^2 D_y^2\right)}
{\beta^4\gamma^4\sigma_{x\beta}^4\sigma_{y\beta}^4\sigma_p^2}.
\end{align}
The $\sigma_{i}$ are the sizes of the beam in the corresponding axes, $D_{x/y}$ are the dispersions and $D_{x/y}^\prime$ the derivatives of the dispersions \citep{piwinskiTouschekEffectStrong1999}.
The scattering rates for more general beam distribution functions can be found through numerical integration \citep{xiaoMonteCarloSimulation2010}.

With the scattering rates defined at every point along the beamline, we may now calculate the total amount of scattering losses by integrating over the scattering coordinates that exceed the machine's momentum apertures and along the length of the particle accelerator.
That is,
\begin{equation}
\label{eq:loss-integral}
    L = \int_{s_\text{beg}}^{s_\text{end}} r(s, \vec{\Theta})a(s, \vec{\Theta})\mathrm{d}\vec{\Theta}\mathrm{d}s,
\end{equation}
where the aperture function is,
\begin{equation}
    a(s, \vec{\Theta}) =
\begin{cases}
1, & \text{if a particle launched at } (s, \vec{\Theta}) \text{ is lost} \\
0, & \text{if it survives},
\end{cases}
\end{equation}
for the position along the beamline $s$ and scattering coordinate $\vec{\Theta}$ (i.e., $p_z$, or $(p_x, p_y)$).
For Coulomb scattering, we must perform a change of variables from spherical coordinates (polar and azimuthal angles) to perform an integral over the transverse momenta.
We describe this procedure in Sec.~\ref{sec:azimuthal-change-of-variables}.

We now consider the rate of particle losses along the beamline.
The rate simply transforms as a density,
\begin{equation}
    \label{eq:scattering-density}
    d(\hat{s}) = \int_R \left(\frac{\partial s}{\partial \hat{s}}\right) a(s, \vec{\Theta})\cdot r(s, \vec{\Theta}) \mathrm{d}\vec{\Theta},
\end{equation}
where $\hat{s}(s, \vec{\Theta})$ is the location-of-loss: the location along the lattice where a particle launched at initial position $s$ and scattering coordinates $\vec{\Theta}$ is eventually deposited.
To make this tractable to compute, we first consider a histogram approach.
We divide the beamline into bins along its length and adjust the aperture function to consider only particles landing inside one of the bins along the machine with edges $s_{\text{lower}}$ and $s_{\text{upper}}$,
\begin{equation}
a(s, \vec{\Theta}) = \begin{cases}
    1 & \text{if } s_{\text{lower}} < \hat{s}(s, \vec{\Theta}) < s_{\text{upper}}, \\
    0 & \text{otherwise}. \\
\end{cases}
\end{equation}
The integral in Eq.~\eqref{eq:loss-integral} then calculates the rate of lost particles in this section of the machine.
The estimate may be made continuous through kernel density estimation \citep{chenTutorialKernelDensity2017},
\begin{equation}
    \label{eq:loss-distribution}
    \tilde{d}(\tilde{s}) = \int_{s_{\text{beg}}}^{s_{\text{end}}} \int_R k\left(\tilde{s}, \hat{s}(s, \vec{\Theta})\right)\cdot a(s, \vec{\Theta})\cdot r(s, \vec{\Theta}) \mathrm{d}s \mathrm{d}\vec{\Theta},
\end{equation}
for some kernel function $k(u, v)$.
The problem of calculating scattering losses and the distribution of deposited particles reduces to knowledge of the scattering rate and the location-of-loss function ($\hat{s}(s, \vec{\Theta})$).
The loss distribution is evaluated using numerical integration over the scattering coordinate(s) and beamline coordinate $s$.

\subsection{Scattering Loss Calculation in LCLS-II}\label{sec:lcls-classical-calc}

In this article, we perform tests against the sc\_sxr lattice from LCLS-II \citepalias{usdoeofficeofsciencescbasicenergysciencesbesLinacCoherentLight2011}.
A code to perform the calculation in Eq.~\eqref{eq:loss-distribution} was implemented in the Python programming language.
The particle accelerator design and analysis tool Bmad was used to track particles through the lattice to calculate location of loss (i.e., $\hat{s}(s, \vec{\Theta})$) \citep{saganBmadRelativisticCharged2006}.
The longitudinal and transverse scattering coordinates were integrated over using a Monte Carlo integral with 16k samples each.
The Monte Carlo integral bounds were truncated where the scattering rate drops to $10^{-3}$ of its value at the system's momentum apertures.
The $s$ coordinate was integrated over using the trapezoid rule with 4k evenly spaced samples.
This is due to limitations in particle tracking codes, which require all particles to be launched from a single $s$ location at a time, so batching them this way has a large performance impact.
The normal kernel was used with a bandwidth of $h=\qty{10}{\metre}$.

\begin{figure}
	\centering
	\includegraphics{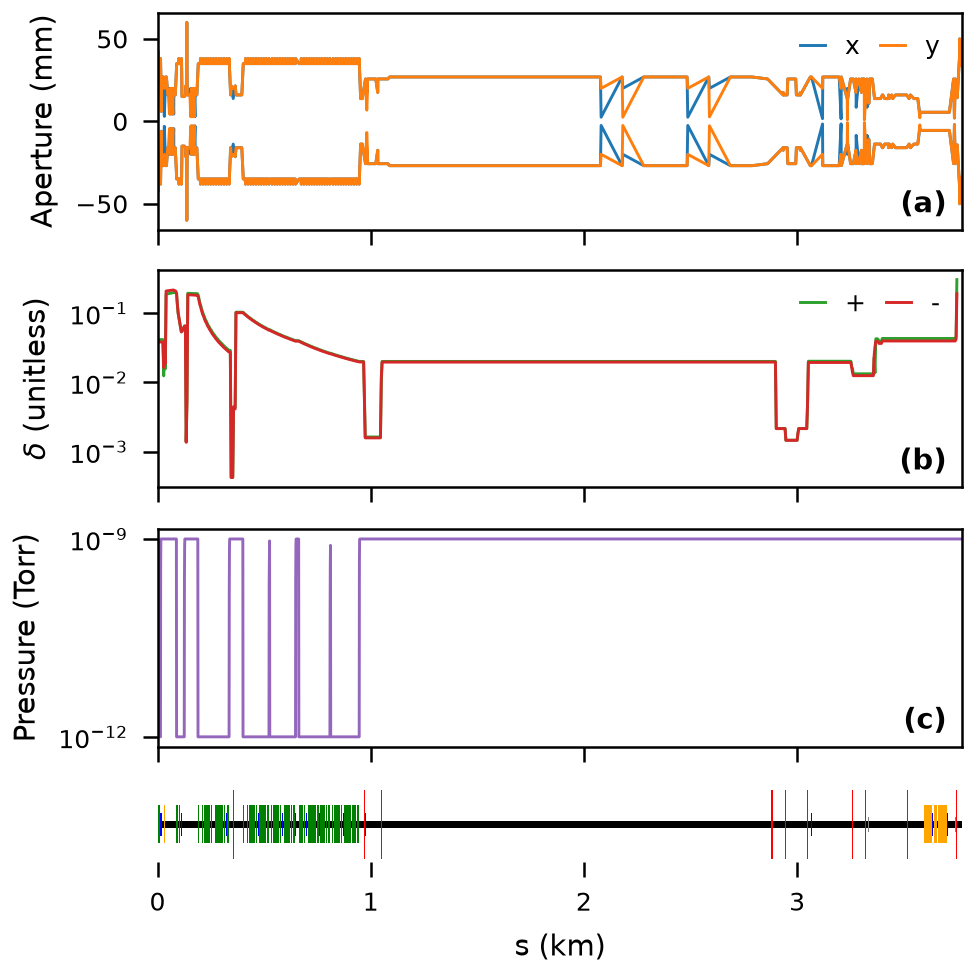}
	\caption[]{Properties of the sc\_sxr lattice from LCLS-II used in scattering calculations. (a) physical apertures; (b) positive and negative longitudinal momentum apertures; (c) residual gas pressure used for the purpose of these calculations. A schematic layout of the machine is shown below for convenience.}
	\label{fig:apertures}
\end{figure}

The calculation of residual gas scattering requires the input of a residual gas spectrum.
We use data measured from the Fermilab Recycler Ring \citep{gounderResidualGasPressure2003}.
The pressure was taken to be \qty{1}{\nano\torr} except in the cryomodules, where it was \qty{1}{\pico\torr}.
Touschek scattering is a nonlinear process and depends on the bunch's density.
To calculate these rates throughout the linac, we used linear transport with a matched beam at the end of the injector (the element ``BEAM0'') having an $x$/$y$ normalized emittance of \qty{0.7}{\micro\metre}, bunch length of \qty{1}{\milli\metre}, and relative energy spread ($\sigma_\delta$) of \num{1e-4}.
The bunch charge also plays a role in all scattering rates and was taken to be \qty{100}{\pico\coulomb}.
The physical aperture, longitudinal momentum aperture, and gas pressure along the machine are shown in Fig.~\ref{fig:apertures}.

These values are meant to produce a realistic test of the location-of-loss surrogate model inspired by a physical machine.
They are not intended to accurately reflect scattering effects inside of LCLS-II and should not be taken as a study of their amount or location in the real machine, only as a test of the accuracy and performance of surrogate models for this accelerator physics application.
In particular, collective effects such as coherent synchrotron radiation play a major role in the longitudinal phase space of the beam and are not reflected in the linear calculation used in this test.

\begin{figure*}
	\includegraphics[width=\linewidth]{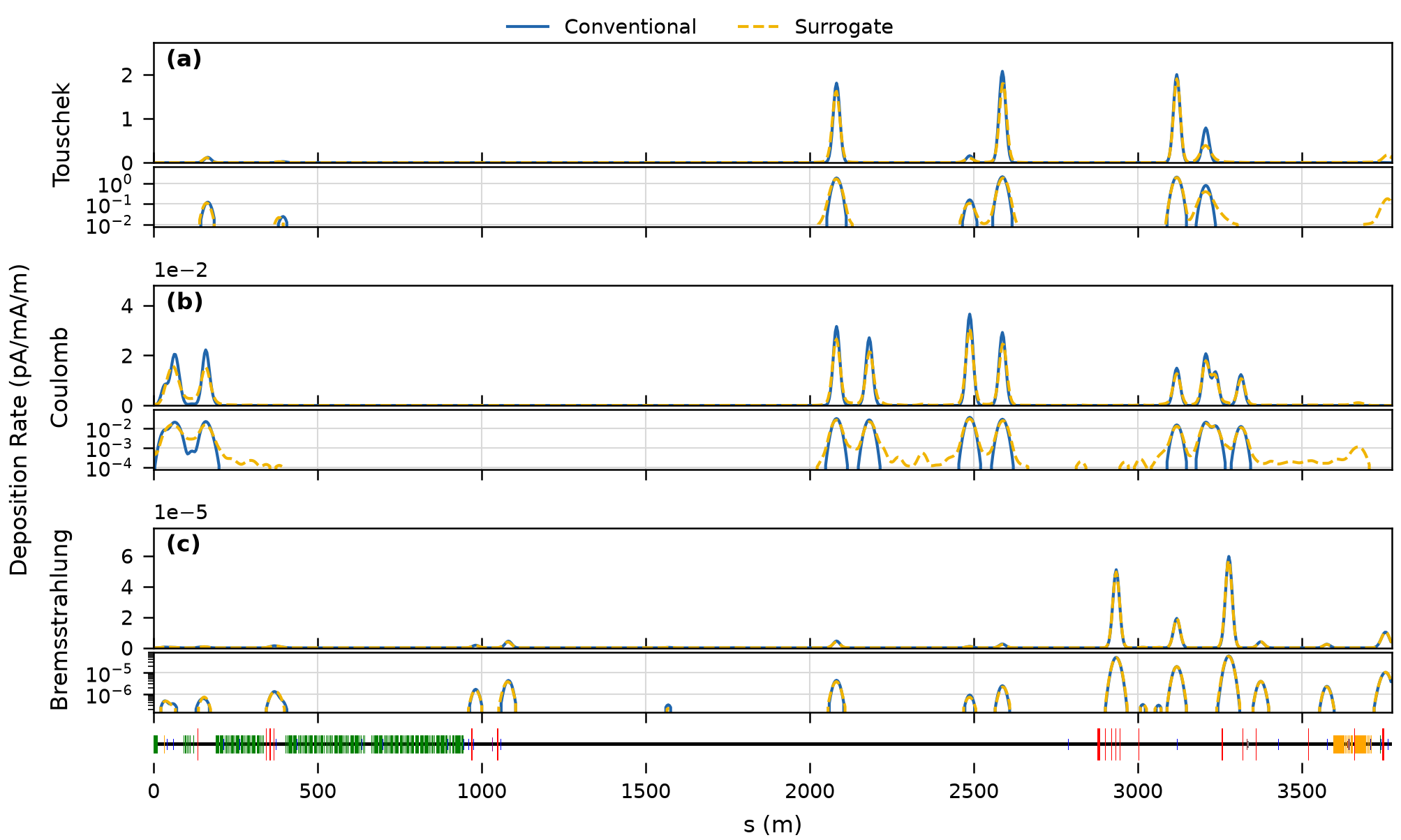}
	\caption[]{Linear and log-scaled deposition rates from the three scattering processes studied in this article using the conventional calculation and location-of-loss surrogate model. (a) Touschek scattering; (b) Coulomb scattering; (c) Bremsstrahlung scattering.}
	\label{fig:scattering-deposition}
\end{figure*}

The results of our calculation are shown in Fig.~\ref{fig:scattering-deposition} in both linear scale and, to reveal some of the smaller peaks, logarithmic scale down to roughly two orders of magnitude below the large scattering peaks.
In this test, Touschek scattering dominates, and the deposition from both Coulomb and Touschek scattering is spiky, with much of the loss in collimators around \qty{2.1}{\kilo\metre}, \qty{2.6}{\kilo\metre}, and \qty{3.1}{\kilo\metre}.
Deposition of losses due to Bremsstrahlung scattering is spread out across the machine.

These calculations were performed on a computer cluster parallelized over 64 cores of an AMD EPYC 9655 processor.
Three evaluations of the scattering code were performed, one for each process.
The total amount of compute used was \qty{234}{\cpuhour}.

\section{A Location-of-Loss Surrogate Model}\label{sec:surrogate}

The expensive part of the calculation in Sec.~\ref{sec:numerical-calc} is the location-of-loss function, $\hat{s}(s, \vec{\Theta})$.
This involves tracking particles through the lattice to find where they crash into the machine's physical aperture.
With this function bottlenecking the scattering calculation, we are motivated to explore replacing it with a fast surrogate model.

In practice, the problem involves the generation of two surrogate models.
One for the longitudinal scattering rates (Touschek and Bremsstrahlung) to replace the tracking of particles kicked along $p_z$ and one for the transverse scattering rate (Coulomb) for particles kicked along $p_x$/$p_y$.
In each case, labeled training data is generated using the same numerical tools as in the conventional calculation.
Particles are launched in Bmad from evenly spaced points along the $s$ coordinate with their scattering coordinate(s) sampled randomly.
The machine learning problem becomes producing a model that can predict the location of particle loss from the location the particle was launched from and the value of its scattering coordinate(s).

We implement each model as a multilayer perceptron.
The inputs of the network are the standardized features from the dataset (i.e., $s$ and either $p_z$ or $p_x$/$p_y$).
The network predicts the single output $(\hat{s} - s)/(s_{\text{end}} - s_{\text{beg}})$ (i.e., the normalized distance the particle survives from where it was launched).

Predicting particle loss comes with some challenges for the model.
First, the apertures of the machine (shown in Fig.~\ref{fig:apertures}) vary by orders of magnitude.
The conventional scattering calculation samples the location of loss linearly, but with bounds that expand and contract according to the scattering rates, which, for this modeling effort, are not known a priori.
Taking the momentum aperture as an important length scale in the problem, if the sampling bounds for dataset generation are taken to include all of the machine aperture, then the aperture at its smallest is less than the average distance between data points and will be missed.
Second, the location-of-loss function contains high-frequency information that will be smoothed out by the spectral bias of neural networks \citep{rahamanSpectralBiasNeural}.
Fourier features \citep{tancikFourierFeaturesLet} are a standard way of dealing with spectral bias, and we explore this in our numerical experiments.

The remainder of this section is dedicated to explaining how we apply logarithmic transformations to the features and then to numerical experiments on the LCLS-II lattice exploring the two proposed solutions for the longitudinal and transverse location-of-loss models.

\subsection{Logarithmic Features}
\label{sec:logarithmic-sampling}
To aid the model in predicting the location of loss as the apertures vary by orders of magnitude, log transformed features are a motivated choice.
These have to be handled differently for longitudinal and transverse scattering, and care must be taken in the transformation used to deal with positive and negative apertures as well as transverse scattering, which exists in a 2D space.

For longitudinal scattering, we write the scattering coordinate as the relative momentum deviation $\delta$ (i.e., $p_z$), which can unfortunately take on both positive and negative values.
We note that there exists a value of $\delta$ (which we call $\delta_{\text{min}}$) within the momentum aperture such that $\hat{s}(s, \delta)=\hat{s}(s, \delta_{\text{min}})=s_{\text{end}}$ for all $|\delta| < \delta_{\text{min}}$ and for all $s$.
This allows us to stitch the data across the two signs together at their shared value for $\hat{s}$ within the aperture.
We suggest the log transform,
\begin{equation}
\label{eq:longitudinal-log-transform}
    \tilde{\delta} \to \text{sign}(\delta)\,\ln(|\delta|/\delta_{\text{min}})/\ln(\delta_{\text{max}}/\delta_{\text{min}}),
\end{equation}
where $\delta_{\text{max}}$ is the upper bound introduced below and the denominator scales the transformed coordinate $\tilde{\delta}$ to lie in $[-1, 1]$.

In addition to noting that particles within the aperture always survive until $s_{\text{end}}$, we argue that there is a $\delta_{\text{max}}$ such that $\hat{s}(s, \delta)\approx\hat{s}(s, \text{sign}(\delta)\delta_{\text{max}})$ for all $|\delta| > \delta_{\text{max}}$.
For an otherwise on-orbit particle kicked by $\delta$, the momentum kick turns into a transverse position at the first region with dispersion.
This offset can be made arbitrarily large through choice of $\delta_{\text{max}}$ such that the particle is lost at this first bend before any other focusing or bending elements.
Any further increases in $\delta$ will have a small effect on location of loss compared to the distance between elements in the machine.

Since the behavior of the longitudinal location-of-loss function is bounded by $\delta_{\text{min}}$ and $\delta_{\text{max}}$, we may generate the dataset by logarithmically sampling the momenta in these two regions (positive and negative sign).
The model is then trained on the features transformed by Eq.~\eqref{eq:longitudinal-log-transform}.
During inference, the same transformation is applied, with the magnitude of the samples clipped to lie in the range $[\delta_{\text{min}}, \delta_{\text{max}}]$.
That is, samples with $|\delta| < \delta_{\text{min}}$ are defined to have location of loss at $\hat{s}(s, \delta_{\text{min}})=s_{\text{end}}$ and samples with $|\delta| > \delta_{\text{max}}$ have their values for $\delta$ clipped at $\text{sign}(\delta)\delta_{\text{max}}$.
This allows the model to make predictions outside of the training set, as we know what the behavior should be for large and small $\delta$.

For the transverse location-of-loss function, we also notice that there is an $r_{\text{min}}$ such that after taking the polar transformation of $(p_x, p_y)$, $\hat{s}(s, \theta, r)=\hat{s}(s, \theta, r_{\text{min}})=s_{\text{end}}$ when $r = \sqrt{p_x^2 + p_y^2} < r_{\text{min}}$.
A particle always survives when it is within the momentum aperture and close enough to the on-orbit particles.
Similarly, for extremely large transverse kicks, the particles are lost at the location they are launched from (they shoot perpendicularly out from the on-orbit particle and into the pipe).
That is, there is an $r_{\text{max}}$ such that $\hat{s}(s, \theta, r)\approx\hat{s}(s, \theta, r_{\text{max}})\approx s$ when $r > r_{\text{max}}$ (using approximately equals again as it will change slightly with transverse momentum still, but in amounts much smaller than are important to the scattering calculation).

With these circular limits, we suggest applying the log-polar transformation to the data to help resolve the problems with the transverse apertures varying by orders of magnitude,
\begin{equation}
\rho \to \ln \sqrt{p_x^2 + p_y^2}, \qquad
\theta \to \operatorname{atan2}\left(p_y, p_x\right).
\end{equation}
The data can be sampled uniformly in the space of $\rho$ and $\theta$ since both are bounded, one by $\ln(r_{\text{min}})$ and $\ln(r_{\text{max}})$, the other by $-\pi$ and $\pi$.
The model can then be trained on the transformed features, and during inference, values of $r$ that are out of range can be clipped back into range as in the longitudinal model to ensure predictions are robust even when outside of the training data (as we know the behavior there a priori).

We have now shown how the longitudinal and transverse data may be log transformed to deal with the location-of-loss function having important features over many orders of magnitude in the scattering coordinate.
We have also pointed out the limiting behavior of the location-of-loss function for large and small momenta and how this can be used to bound the dataset during generation and provide extrapolation (although basic) during inference.

\begin{figure*}
	\includegraphics[width=\linewidth]{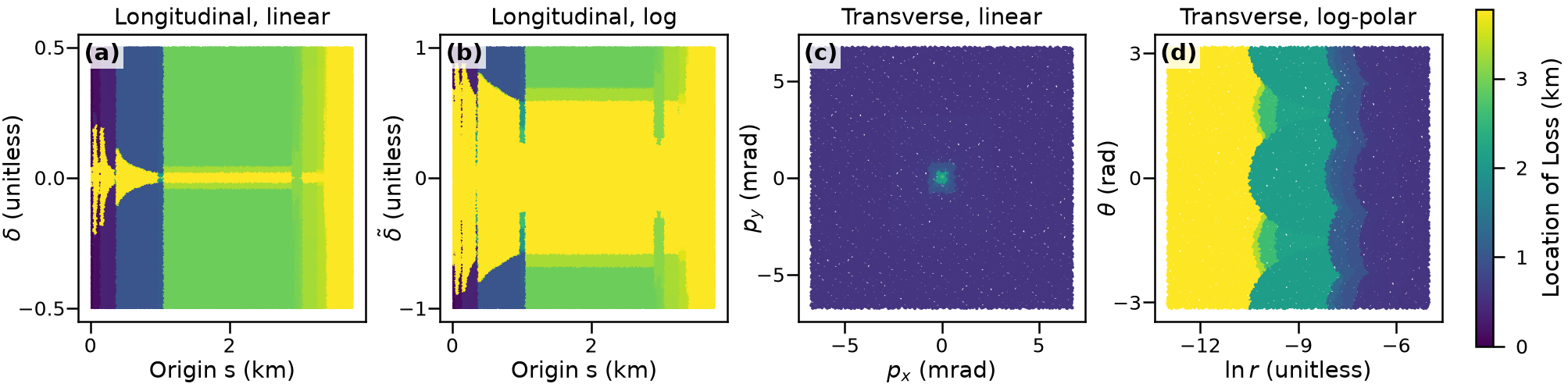}
	\caption[]{Datasets used for training the location-of-loss model on the LCLS-II sc\_sxr lattice. (a) linearly sampled longitudinal loss; (b) longitudinal location of loss sampled and transformed as in Eq.~\eqref{eq:longitudinal-log-transform}; (c) linearly sampled transverse loss at a single $s$ location; (d) log-polar sampled and transformed transverse loss data at the same $s$ location as in (c).}
	\label{fig:datasets}
\end{figure*}

\subsection{Numerical Experiments}
\label{sec:numerical-experiments}
In this section, we compare the performance of models with and without the logarithmic feature scaling as well as with and without Fourier features through hyperparameter tuning experiments.
For a fair comparison between the two data sampling methods and to better align our metrics with the application of scattering calculations, models were evaluated on a held-out dataset using the same sampling method as the scattering codes.
That is, at every $s$ position, a momentum cutoff is chosen based on a threshold value of the scattering rate, and linear sampling of the scattered momenta is performed up to that value.
Since this is the same sampling used in the Monte Carlo integral in Sec.~\ref{sec:numerical-calc}, validation metrics evaluated on this dataset should better reflect real-world performance of the model.

For each of the model types, three datasets were created: a validation dataset and linearly and logarithmically sampled training datasets.
For all of the longitudinal datasets, 2048 samples along $\delta$ were generated at each of 4k evenly spaced points along $s$.
The bounds were $\delta_{\text{max}}=0.5$ and $\delta_{\text{min}}=\num{2e-4}$, where for linear sampling the minimum value is dropped and samples are drawn over $[-0.5, 0.5]$.
For the transverse datasets, 8192 samples were generated over the scattering coordinates at each of 4k evenly spaced locations along $s$, except in the case of the validation set, which used 20k transverse samples at 1k evenly spaced locations along $s$.
For the logarithmic dataset, $r_{\text{min}}$ was \num{2.26e-6} and $r_{\text{max}}$ was \num{0.0067} for $p_x$/$p_y$ normalized by the reference momentum (i.e., $p_{x/y}/p_0$).
For the linear dataset, the momenta were sampled uniformly from an axis aligned bounding box with $|p_{x/y}| < \num{0.0067}$.
The bounds for both the longitudinal and transverse datasets were chosen based on aperture and the condition that the location of loss stops changing as momentum continues to increase.
The linear and logarithmic datasets are shown in Fig.~\ref{fig:datasets}.

Hyperparameter tuning experiments were run over all combinations of sampling method and presence or lack of Fourier features.
Optimizations were carried out in Optuna using the tree-structured Parzen estimator algorithm, with the validation dataset mean absolute error (MAE) as the minimization target \citep{akibaOptunaNextgenerationHyperparameter2019,watanabeTreeStructuredParzenEstimator2026}.
Each architecture choice was given equal resources during the tuning experiment (four NVIDIA L4 GPUs for \qty{48}{\hour} of wall time).
Each model was trained with the AdamW optimizer with cosine annealing (without warm restarts) \citep{loshchilovDecoupledWeightDecay2019,loshchilovSGDRStochasticGradient2017}.
A listing of the final tuned hyperparameter values from the experiment is in Table~\ref{tab:loss-model-hyperparameters}.

\begin{table*}
\centering
\caption{Final tuned hyperparameters of the longitudinal and transverse scattering loss models. Results of
  hyperparameter tuning with equal resources per experiment. Fourier features were sampled from the normal distribution with different scales for $s$ and the momentum coordinates (``Gaussian scale, momentum'' and ``Gaussian scale, $s$''). The number of Fourier features used is ``Embedding size.''}
\label{tab:loss-model-hyperparameters}
\renewcommand{\arraystretch}{1.125}
\begin{tabular}{l cccc cccc}
  \toprule
  & \multicolumn{4}{c}{Longitudinal scattering} & \multicolumn{4}{c}{Transverse scattering} \\
  \cmidrule(lr){2-5} \cmidrule(lr){6-9}
  Logarithmic & $\times$ & $\times$ & \checkmark & \checkmark & $\times$ & $\times$ & \checkmark & \checkmark \\
  Fourier features & $\times$ & \checkmark & $\times$ & \checkmark & $\times$ & \checkmark & $\times$ & \checkmark \\
  \midrule
  Epochs & $199$ & $114$ & $208$ & $170$ & $64$ & $64$ & $64$ & $64$ \\
  Batch size & $4096$ & $2048$ & $4096$ & $8000$ & $4096$ & $4096$ & $4096$ & $4096$ \\
  Learning rate & \num{4.0e-4} & \num{6.0e-4} & \num{1.7e-3} & \num{1.1e-3} & \num{8.2e-4} & \num{3.9e-4} & \num{7.0e-4} & \num{6.2e-4} \\
  Weight decay & \num{1.3e-3} & \num{6.5e-4} & \num{1.0e-4} & \num{2.1e-3} & \num{4.3e-5} & \num{1.2e-3} & \num{1.3e-3} & \num{2.7e-4} \\
  \begin{tabular}[c]{@{}l@{}}Cosine min. \\ learning rate\end{tabular} & $10^{-5}$ & $10^{-5}$ & $10^{-5}$ & $10^{-5}$ & $10^{-5}$ & $10^{-5}$ & $10^{-5}$ & $10^{-5}$ \\
  Hidden width & $256$ & $256$ & $256$ & $128$ & $512$ & $362$ & $512$ & $362$ \\
  Hidden layers & $8$ & $6$ & $8$ & $8$ & $10$ & $8$ & $10$ & $10$ \\
  Activation & ReLU & ReLU & ReLU & ReLU & ReLU & ReLU & ReLU & GELU \\
  Embedding size & -- & $256$ & -- & $256$ & -- & $512$ & -- & $128$ \\
  \begin{tabular}[c]{@{}l@{}}Gaussian scale, \\ momentum\end{tabular} & -- & $2.20$ & -- & $0.95$ & -- & $0.57$ & -- & $0.51$ \\
  Gaussian scale, $s$ & -- & $2.84$ & -- & $2.76$ & -- & $0.28$ & -- & $2.09$ \\
  \bottomrule
\end{tabular}

\vspace{2pt}
\end{table*}

The final tuned models were retrained eight times with different random seeds to collect statistics on performance on the validation set.
The statistics of the MAE against the validation set over these runs are shown in Table~\ref{tab:location-of-loss-validation}.
The data shows that for both the longitudinal and transverse scattering models, benefit is found from both the logarithmic sampling strategy described in Sec.~\ref{sec:logarithmic-sampling} and Fourier features.
We use the best performing model from each in further experiments related to evaluating it against the conventional calculation.

\begin{table}[htbp]
  \centering
  \caption{Mean and standard error (in parentheses) of eight runs of the final tuned models' performance. Performance is measured by mean absolute error (MAE) against the scattering validation dataset.}
  \label{tab:location-of-loss-validation}
  \renewcommand{\arraystretch}{1.25}
  \begin{tabular}{c l l}
    \toprule
    & \textbf{Model} & \textbf{Validation MAE (m)} \\
    \midrule
    \multirow{4}{*}{\rotatebox[origin=c]{90}{Transverse}}
      & Log-Polar, Fourier  & 7.1 (0.1) \\
      & Log-Polar, Standard & 11.5 (0.2) \\
      & Linear, Fourier     & 143.4 (1.9) \\
      & Linear, Standard    & 141.7 (2.0) \\
    \midrule
    \multirow{4}{*}{\rotatebox[origin=c]{90}{Longitudinal}}
      & Log, Fourier     & 0.56 (0.01) \\
      & Linear, Fourier  & 1.3 (0.03) \\
      & Log, Standard    & 1.9 (0.07) \\
      & Linear, Standard & 5.4 (0.17) \\
    \bottomrule
  \end{tabular}
\end{table}

\section{Comparison of Conventional and Surrogate Scattering Calculations}\label{sec:comparison}

To evaluate the performance of the location-of-loss surrogate model on a real world example, we turn back to our calculations in Sec.~\ref{sec:numerical-calc}.
The surrogate models are a direct stand-in for $\hat{s}(s, \vec{\Theta})$ and can be used directly with the existing scattering codes that implement Eq.~\eqref{eq:loss-distribution}.

The integral was again solved using trapezoid integration with 4k points along $s$ and a Monte Carlo integral with 16k samples along the scattering coordinate(s).
We note that the surrogate model, unlike particle tracking codes, treats sampling in all arguments to $\hat{s}(s, \vec{\Theta})$ equally, which opens the possibility of treating them uniformly and including $s$ in the Monte Carlo integral instead of handling it independently through the trapezoid rule.
For the purpose of comparisons with the conventional calculation, however, we keep it the same here.
Particles are counted in the code as surviving if the models report location of loss as greater than $s_{\text{end}}$ minus a tolerance, which was set to \qty{7}{\metre} for the longitudinal model and \qty{70}{\metre} for the transverse model.
All other settings in the calculation were kept the same as in the conventional case.

We repeated the three calculations from before (Bremsstrahlung, Coulomb, and Touschek scattering) using the surrogate model instead of Bmad particle tracking for the location-of-loss function.
Our results are shown alongside those from Sec.~\ref{sec:lcls-classical-calc} in Fig.~\ref{fig:scattering-deposition}.

The deposition rates calculated with the surrogate model agree well with the results from the conventional calculation.
Additional scattering at a density roughly $10^{2}$ below the peaks does appear for Coulomb scattering in the first \qty{400}{\metre} of the machine, over \qtyrange{2.2}{2.4}{\kilo\metre}, around \qty{2.8}{\kilo\metre}, and near the end of the beamline.
For Touschek scattering, the surrogate underestimates the peak at \qty{3.2}{\kilo\metre} and predicts spurious losses near the end of the beamline at \qty{3.75}{\kilo\metre}.
The error in the total amount of scattering losses was \qty{4}{\percent} for Touschek scattering, \qty{4}{\percent} for Coulomb scattering, and \qty{0.2}{\percent} for Bremsstrahlung scattering.
The coefficients of determination, with the conventional calculations treated as ground truth, were $R^2=0.97$ for Touschek scattering, $R^2=0.96$ for Coulomb scattering, and $R^2=0.99$ for Bremsstrahlung scattering.

\begin{figure}
	\centering
	\includegraphics{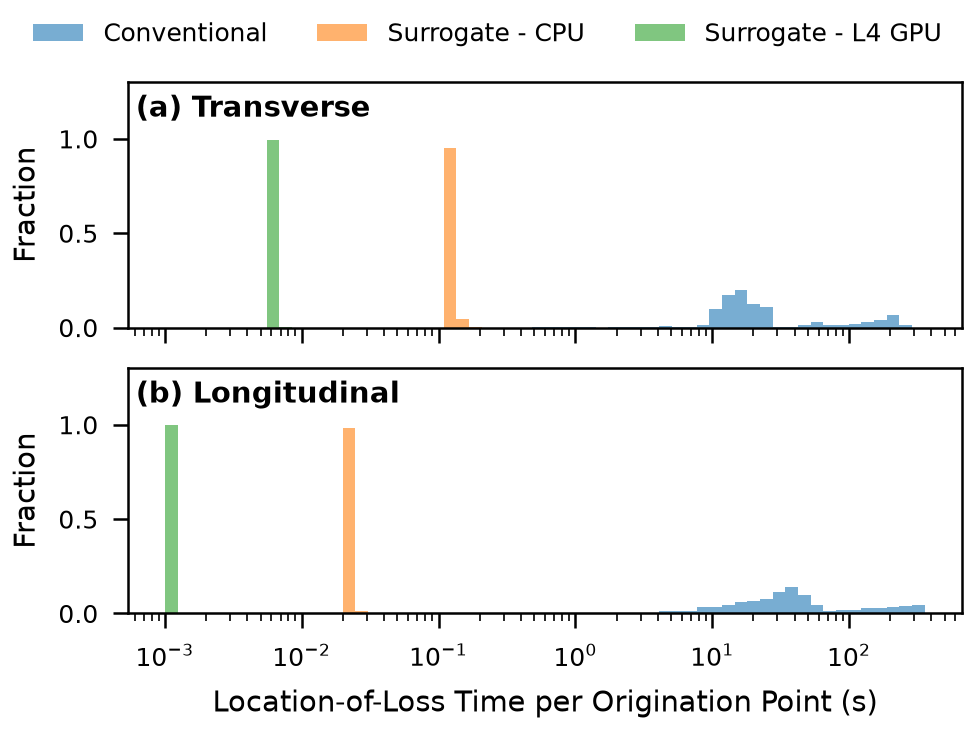}
	\caption[]{Timing of surrogate model and particle tracking (conventional) methods for computing location of loss for each batch of 16k particles in the scattering calculations. (a) transverse scattering (Coulomb); (b) longitudinal scattering (combined Touschek and Bremsstrahlung).}
	\label{fig:timing}
\end{figure}

The key difference between the two approaches is the speed of the calculation.
We quantify performance with inference on a server that has two AMD EPYC 9355 CPUs and is allowed to use a single NVIDIA L4 GPU.
The location of loss is evaluated in the scattering codes themselves.
Each $s$ location is considered one batch for the purpose of passing to either the surrogate model or to the particle tracking code.
Each scattering calculation was run once again, and timing statistics were collected on both CPU and GPU.
The results are shown in Fig.~\ref{fig:timing} with the two longitudinal scattering codes, which had nearly identical timing distributions, combined into one histogram.
The surrogate models reduce the location-of-loss calculation from tens of seconds to milliseconds.

\section{Conclusion}\label{sec:conclusion}

In this article, we have laid out how surrogate models representing the location-of-loss function ($\hat{s}(s, \vec{\Theta})$) in particle scattering formulas can be used to speed up calculations of beam loss by \numrange{200}{2000}$\times$ (for CPU inference) or \numrange{3300}{40000}$\times$ (for GPU inference).
Our work on sampling in Sec.~\ref{sec:logarithmic-sampling} and our experiments on the LCLS-II lattice show how it is possible to train a model that captures apertures that change by orders of magnitude throughout the machine.
We show that Fourier features are effective at avoiding spectral bias in the high-frequency loss data.

The location-of-loss surrogate has the special property that constructing the surrogate modeling dataset and then calculating the scattering deposition rates for the three processes studied in this article is faster than the conventional calculation alone.
That is, unlike some beam physics surrogate models, where the cost of generating training data must be amortized over enough evaluations of the model to be worthwhile, an end user will always see time savings by constructing the surrogate.
Generation of the datasets in this article cost the equivalent of tracking 41M particles through Bmad, while the conventional calculations used 192M particles, a difference of \qty{185}{\cpuhour} with our compute resources.
Training the models takes \qty{2}{\hour} on a GPU, and inference in the scattering codes then takes a bit more than a minute.

It may be possible to generate a single ``global'' surrogate model of location of loss for both longitudinal and transverse scattering calculations.
The log-spherical transform, the 3D equivalent of the log-polar transformation for $p_x$/$p_y$/$p_z$ data, could be used to sample the aperture as it changes over orders of magnitude.

Further, it is possible to train the location-of-loss model on multiple optics settings of the lattice, inputting magnet and cavity parameters as features to the model.
This would allow designers and operators to explore the location of loss quickly as the settings of the lattice are changed.
Such a model would also have applications in dynamic aperture optimization, as the location-of-loss model encodes all of the information needed to calculate dynamic aperture efficiently.

When machine learning models such as the location-of-loss surrogate speed up calculations by orders of magnitude, they do more than improve the efficiency with which scientists can design and analyze machines.
They also open up new ways for these calculations to be used.
With an appropriate compute accelerator, our numerical experiments show that a \qty{234}{\cpuhour} calculation that used to be performed on a computer cluster can be performed in \qty{80}{\second} (\qty{8}{\second} each for the longitudinal scattering rates, \qty{65}{\second} for the transverse scattering rate).
This can be further reduced to \qty{10}{\second} with 8k samples integrated over 1k positions along the accelerator, convergence settings that we found still give accurate results.
Additional improvements could be seen with more powerful GPUs or techniques like quantization and mixed-precision inference \citep{gholamiSurveyQuantizationMethods2021}.
The location-of-loss surrogate unlocks near-real-time scattering loss calculations accessible in the control room as information about residual gas pressure and beam properties changes or for designers in the creation and optimization of machines.

\appendix
\setcounter{equation}{0}
\renewcommand{\theequation}{\thesection.\arabic{equation}}

\section{Change of Variables from Spherical to Cartesian Scattering Angles}
\label{sec:azimuthal-change-of-variables}
Scattering cross sections are often given in terms of the polar and azimuthal scattering angles ($\theta$ and $\phi$).
This poses a challenge to the calculations in this article, where the integration of differential cross sections should be performed over the Cartesian angles ($x^\prime$ and $y^\prime$) instead to allow for tracking of the particles through the lattice.
In this appendix, we derive the appropriate change of variables in integrals over the polar and azimuthal angles to let us operate in Cartesian coordinates.

The total scattering cross section is related to the differential cross section by the integral,
\begin{equation}
    \sigma = \int_S \left(\frac{\mathrm{d}\sigma}{\mathrm{d}\Omega}\right) \mathrm{d}\Omega = \int_0^{2\pi} \int_0^\pi \left(\frac{\mathrm{d}\sigma}{\mathrm{d}\Omega}\right)\sin(\theta) \mathrm{d}\theta\mathrm{d}\phi,
\end{equation}
where $\Omega$ is the solid angle and $S$ is the surface containing all states the particle can scatter into.
The Cartesian and spherical coordinates are related by the transformations,
\begin{align*}
\theta & \rightarrow \arctan\left(\sqrt{{x'}^2 + {y'}^2}\right), \\
\phi & \rightarrow \operatorname{atan2}\left(y', x'\right).
\end{align*}
By calculating the Jacobian of the transformation, we find that these relationships give us the integral,
\begin{equation}
    \sigma = \int_{-\infty}^\infty\int_{-\infty}^\infty \frac{\left. \left(\sin(\theta)\cdot\frac{\mathrm{d}\sigma}{\mathrm{d}\Omega}\right)\right|_{\theta=\arctan\left(\sqrt{{x'}^2 + {y'}^2}\right)}}{(1 + {x'}^2 + {y'}^2)\sqrt{{x'}^2 + {y'}^2}} \mathrm{d}x^\prime\mathrm{d}y^\prime.
\end{equation}
Using $\sin(\arctan(x)) = x/\sqrt{1+x^2}$, this simplifies to,
\begin{equation}
    \sigma = \int_{-\infty}^\infty\int_{-\infty}^\infty \frac{\left. \frac{\mathrm{d}\sigma}{\mathrm{d}\Omega}\right|_{\theta=\arctan\left(\sqrt{{x'}^2 + {y'}^2}\right)}}{(1 + {x'}^2 + {y'}^2)^{3/2}} \mathrm{d}x^\prime\mathrm{d}y^\prime.
\end{equation}
The integrand can be further multiplied by a function that represents the accelerator's transverse momentum aperture to get a cross section for particle loss from that region of the accelerator as described in Sec.~\ref{sec:numerical-calc}.

\printcredits

\section*{Declaration of competing interest}
The author declares that they have no known competing financial interests or personal relationships that could have appeared to influence the work reported in this paper.

\section*{Funding}
This research did not receive any specific grant from funding agencies in the public, commercial, or not-for-profit sectors.

\section*{Data availability}
The datasets were generated from the publicly available LCLS-II sc\_sxr lattice using the procedures described in this article and are available from the corresponding author upon reasonable request.

\bibliographystyle{cas-model2-names}

\bibliography{scattering-surrogate}

\end{document}